# Coherent photonic random number generation using the complex electric-field amplitude of a chaotic semiconductor laser

**SHOTA KUDO,[1] RYO FUNABASHI,[1] YUUKI TSURUMI,[1] KAZUTAKA KANNO,[1] AND ATSUSHI UCHIDA[1,*]**

*[1]Department of Information and Computer Sciences, Saitama University, 255 Shimo-okubo, Sakura-ku, Saitama City, Saitama 338-8570, Japan*
**auchida@mail.saitama-u.ac.jp*

**Abstract:** Large quantities of random numbers are required in information security, large-scale numerical simulations, and generative artificial intelligence. High-speed physical random number generation has been demonstrated using the intensity dynamics of chaotic semiconductor lasers. The complex electric-field amplitude of a chaotic semiconductor laser contains phase information in addition to intensity information, offering opportunities to exploit phase-related dynamics as entropy sources for high-speed random number generation. In this study, we experimentally demonstrate coherent random number generation based on the real and imaginary parts of the complex electric-field amplitude of a chaotic semiconductor laser with optical feedback, measured by optical coherent detection. We reconstruct the phase and the instantaneous frequency detuning relative to the local oscillator. These observables are compared with the directly detected intensity by estimating the min-entropy per sample and performing statistical tests on the generated bit sequences. Under the experimental conditions, the real and imaginary parts of the complex electric-field amplitude and the phase exhibit higher min-entropy per sample than the intensity and frequency, and support random bit extraction from higher bit positions that pass the statistical tests. Parallel random bit generation is achieved at an aggregate rate of 500 Gb/s by interleaving the real and imaginary parts and applying delayed exclusive-OR post-processing. These results provide experimental guidance for selecting physical observables and exploiting complex electric-field dynamics for ultrafast random number generation using chaotic optical sources.

Keywords: Random number generation, optical coherent detection, semiconductor lasers, chaos, information security

## 1. Introduction

Random numbers are essential in information security, large-scale numerical simulations, and generative artificial intelligence. There are two types of random numbers: pseudorandom numbers generated by software algorithms and physical random numbers generated from physical phenomena. Pseudorandom number generators produce reproducible sequences from the same initial state, whereas physical random number generators exploit inherently unpredictable physical processes. Physical random numbers have attracted considerable attention in information security because of the importance of unpredictability. However, physical random number generators based on thermal noise in semiconductor devices typically operate at relatively low generation rates on the order of Mb/s [1].

Physical random number generation using chaotic semiconductor lasers has been proposed, and high-speed random number generation on the order of Gb/s has been achieved [1-28]. Most studies on physical random number generation using lasers have exploited optical intensity dynamics, which can be readily measured by photodetectors and oscilloscopes. However, semiconductor lasers exhibit dynamics in several physical variables, including optical intensity, carrier density, and optical phase (or frequency). For example, carrier-density dynamics in a semiconductor laser have been utilized for random number generation by directly measuring the voltage across the laser operated under current injection [29]. The use of optical phase and carrier-density dynamics may provide access to additional entropy and enable higher entropy generation rates than those achievable using intensity fluctuations alone.

Photonic random number generation has employed phase noise and heterodyne beat signals in addition to intensity fluctuations. Random number generation from quantum phase noise has been reported by coherently detecting the phase difference between two independent lasers [30]. High-speed parallel random bit generation has been reported using optical and electrical heterodyne detection of an optically injected chaotic semiconductor laser [31]. Physical random number generation based on heterodyne and balanced delayed homodyne detection has also been investigated to exploit optical signals containing phase information [32]. In addition, white chaos with a flat spectrum over a wide frequency range can be generated by optical heterodyne detection of two chaotic semiconductor lasers and used for high-quality random bit generation [33–35]. These previous studies demonstrate that optical phase information, in addition to optical intensity fluctuations, can be utilized as an entropy source for physical random number generation. However, a systematic and quantitative comparison of the entropy associated with different physical observables of the same chaotic semiconductor laser using a common experimental and evaluation framework remains an important research issue. In particular, it is of fundamental interest to clarify whether optical phase dynamics provide higher entropy than optical intensity dynamics and whether the real and imaginary parts of the complex electric-field amplitude can be exploited for parallel random number generation. These questions are important for understanding the physical properties of chaotic lasers and for maximizing the random bit generation rate obtainable from a single chaotic semiconductor laser.

In experimental studies of chaotic lasers, the real-time frequency dynamics of chaotic semiconductor lasers have been observed in the regime of low-frequency fluctuations using optical heterodyne detection [36,37]. In these studies, optical intensity and frequency dynamics were the primary observables for characterizing chaotic lasers. The instantaneous optical frequency was estimated using a sliding fast Fourier transform (FFT) of the heterodyne beat signal. This approach involves a trade-off between temporal and frequency resolution because a longer temporal window is required to achieve higher frequency resolution. Consequently, the observation of rapid frequency fluctuations is limited by the temporal window used for spectral analysis.

In contrast, optical coherent detection using a 90° optical hybrid enables the direct and simultaneous measurement of the real and imaginary parts of the complex electric-field amplitude [38]. The measured signals can be directly utilized as entropy sources for physical random number generation without spectral analysis. Furthermore, the instantaneous phase and frequency detuning can be reconstructed from the measured complex electric-field amplitude without the use of a sliding FFT. Another advantage of this approach is that the temporal evolution of the complex electric-field amplitude can be directly visualized as a trajectory in the complex plane. Such measurements provide an opportunity to investigate fast chaotic dynamics in the complex plane on time scales shorter than those associated with low-frequency fluctuations. The experimental characterization of these fast dynamics is also important for understanding the entropy associated with different representations of the complex electric-field amplitude.

In this study, we experimentally demonstrate coherent random number generation using the complex electric-field amplitude of a chaotic semiconductor laser with optical feedback, measured by optical coherent detection. We simultaneously acquire the real and imaginary parts of the complex electric-field amplitude using a 90° optical hybrid and two balanced photoreceivers. We also reconstruct the phase and the instantaneous frequency detuning relative to the local oscillator. We compare these observables with the simultaneously measured, directly detected intensity of the same chaotic laser. All five observables are evaluated using a common procedure for estimating min-entropy per sample and performing statistical tests of randomness. This systematic comparison allows us to investigate whether phase-related observables provide higher entropy than optical intensity dynamics and to identify suitable physical observables for high-speed random number generation under the experimental conditions. Furthermore, we evaluate the cross-correlation between the real and imaginary parts of the complex electric-field amplitude to investigate their potential for parallel bit extraction and interleave their bit streams for parallel random bit generation from a single chaotic laser output. We improve the random bit generation rate by combining this approach with delayed exclusive-OR (XOR) post-processing. Building on previous measurements of the complex electric-field amplitude of a semiconductor laser with optical feedback [39,40], the present study systematically examines coherent random number generation by comparing five observables, estimating min-entropy per sample, performing statistical tests of randomness, and evaluating the rate of parallel random bit generation.

## 2. Experimental investigation of complex electric-field amplitude using coherent detection

### *2.1 Experimental setup*

Figure 1 shows a schematic of our experimental setup for measuring the complex electric-field amplitude of a chaotic semiconductor laser using optical coherent detection [38]. The optical output from the semiconductor laser (Laser 1, NTT Electronics, KELD1C5GAAA, wavelength of 1548 nm) is split into two signals by a fiber coupler (Coupler): one is fed back to Laser 1 by a fiber reflector, and the other is used for detection. The light from the fiber reflector passes through another coupler and is reinjected into Laser 1 to generate chaotic output. The chaotic laser output is split into two paths by a fiber coupler: one for direct detection of the optical intensity and the other for optical coherent detection. The signal in the direct-detection path is attenuated and converted into an electrical signal by a photodetector (PD, Newport, 1544-B, 12 GHz bandwidth). The signal in the coherent-detection path is attenuated and injected into a 90° optical hybrid (Kylia, 04866-COH24X-FCAPC-PM). A continuous-wave tunable semiconductor laser (Laser 2, Alnair Lab, TLG-200-S2CNNN-B-FA) serves as the local oscillator (LO) and is injected into the 90° optical hybrid together with the chaotic laser signal. In the 90° optical hybrid, the LO signal is phase-shifted by 0°, 90°, 180°, and 270° relative to the chaotic signal from Laser 1, and the signals interfere. The resulting optical signals are sent to balanced photoreceivers (Balanced PD1 and PD2, Optilab, BPR-23-M, 23 GHz bandwidth), which measure optical intensity differences $I_I$ and $I_Q$, yielding electrical signals proportional to the real and imaginary parts of the complex electric-field amplitude in the LO reference frame. The real and imaginary parts are recorded by a digital oscilloscope (Tektronix, DPO73304D, 33 GHz bandwidth) at a sampling rate of 50 GS/s. The real part, the imaginary part, and the intensity are measured simultaneously, with the relative delays adjusted using the deskew function of the oscilloscope. The corresponding RF spectra are also measured using an RF spectrum analyzer (Keysight, N9010A-544, 44 GHz bandwidth). The principle of optical coherent detection is described in the Appendix.

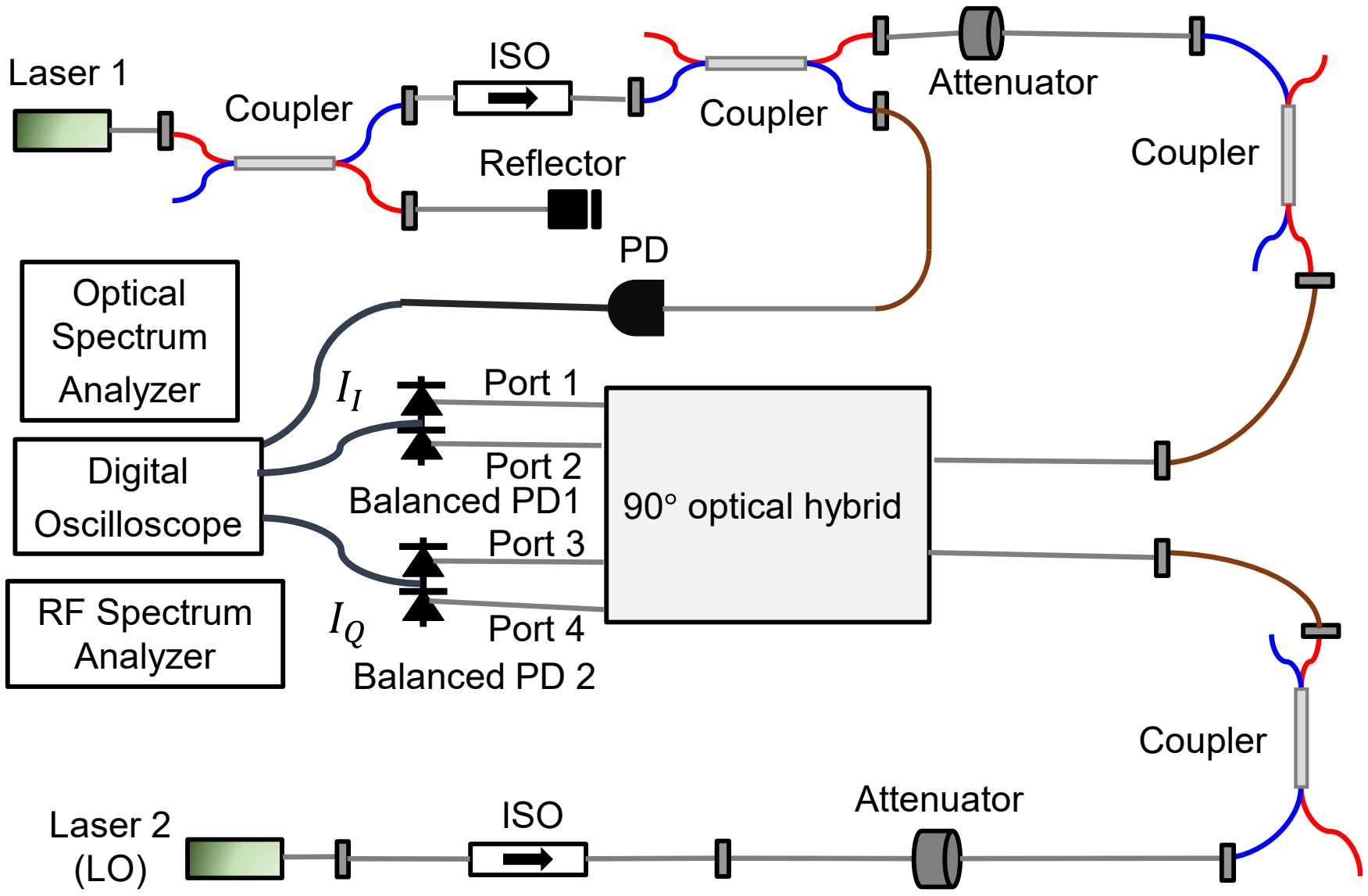

Fig. 1. Experimental setup for measuring the complex electric-field amplitude of a chaotic semiconductor laser using optical coherent detection. Optical feedback generates chaotic laser output. A 90° optical hybrid and two balanced photoreceivers extract the real and imaginary parts, while a separate photodetector measures the optical intensity. ISO: isolator; LO: local oscillator; PD: photodetector; RF: radio frequency. Ports 1–4 correspond to those described in the Appendix.

We reconstruct the phase dynamics of the output of Laser 1 from the experimentally measured real and imaginary parts of the complex electric-field amplitude (see the Appendix for details). We investigate the phase dynamics by varying the LO wavelength while keeping the center wavelength of Laser 1 at 1548.302 nm. Figure 2 shows how the phase dynamics change as the LO wavelength is varied. The temporal slope of the unwrapped phase is proportional to the instantaneous frequency detuning between Laser 1 and the LO. The mean phase slope decreases as the LO wavelength decreases. Based on these results, we set the LO wavelength to 1548.302 nm, at which the mean phase slope (and hence the mean frequency detuning) is closest to zero.

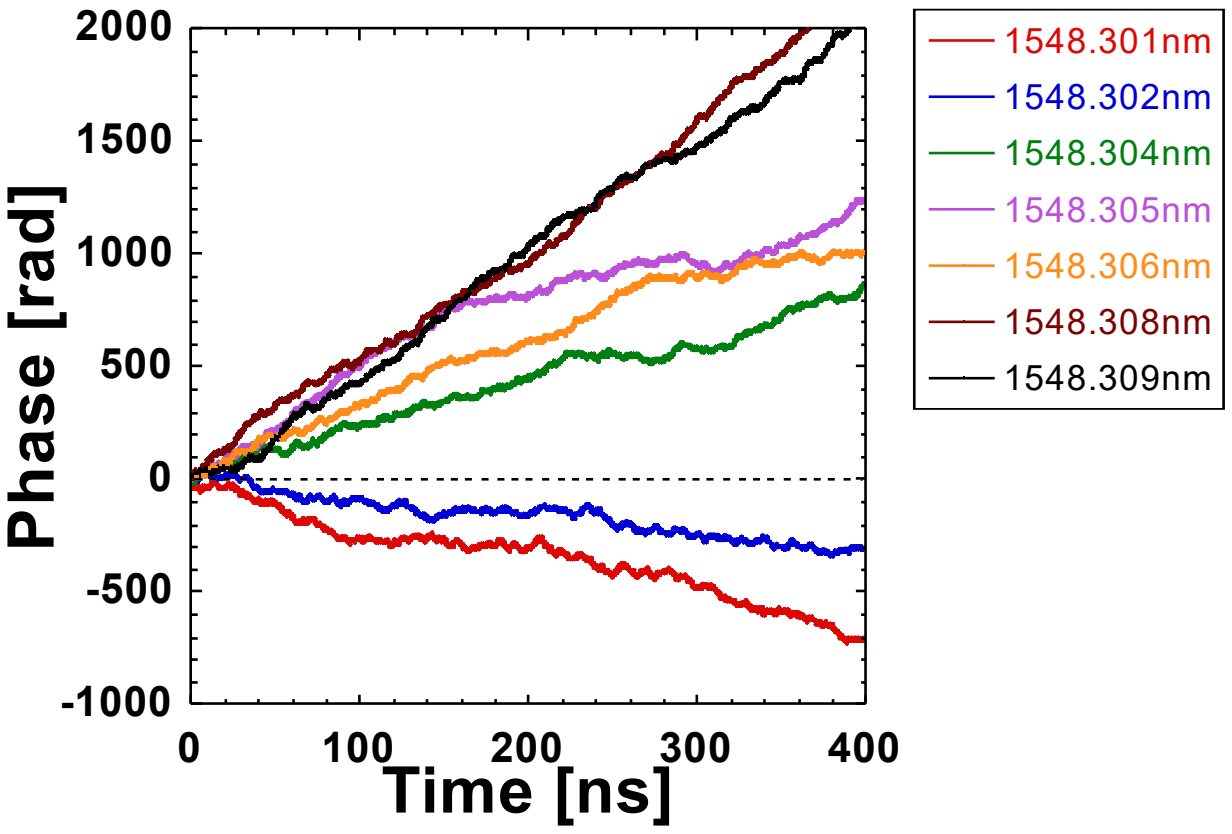

Fig. 2. Reconstructed phase dynamics of the output of Laser 1 for different LO wavelengths. The dotted line indicates zero phase. The center wavelength of Laser 1 is set to 1548.302 nm.

### *2.2 Experimental results*

First, we measure the temporal dynamics of the five observables (intensity, real part, imaginary part, phase, and frequency) with the mean phase slope close to zero, as shown in Fig. 3. In Fig. 3(a), the optical intensity, which is proportional to the squared magnitude of the complex electric-field amplitude, is measured directly using a photodetector. The intensity waveform is inverted by the photodetector in this experiment. In Figs. 3(b) and 3(c), the real and imaginary parts of the complex electric-field amplitude $I_I$ and $I_Q$ are measured using the two balanced photoreceivers, respectively. The phase is reconstructed from the argument of the complex electric-field amplitude and wrapped to the interval from 0 to $2\pi$. The wrapped waveform shown in Fig. 3(d) is used because a bounded waveform is suitable for quantization in random number generation. The instantaneous frequency detuning is recovered from the time derivative of the unwrapped phase, as shown in Fig. 3(e) (see the Appendix). All five observables exhibit irregular temporal fluctuations characteristic of chaotic laser dynamics.

The frequency spectra of the five observables are shown in Fig. 4. The RF spectra of the optical intensity and the real and imaginary parts are measured using the RF spectrum analyzer with the photodetector and the balanced photoreceivers, respectively, as shown in Figs. 4(a)–4(c). In contrast, the spectra of the phase and frequency dynamics are calculated by applying an FFT to the temporal waveforms reconstructed from the real and imaginary parts. The RF spectrum of the intensity exhibits a peak corresponding to the relaxation oscillation frequency of the semiconductor laser, whereas the spectra of the real part, the imaginary part, the phase, and the frequency are flatter.

To evaluate the min-entropy per sample of the five observables, we perform 8-bit quantization of the five temporal waveforms in Fig. 3. Each sample is represented by an 8-bit signed integer ranging from $-128$ to 127. We adjust the quantization range and its center for each observable. Figure 5 shows the histograms after 8-bit quantization. The quantization ranges are set to multiples of the standard deviation $\sigma$ of the temporal waveforms, and their centers are adjusted so that the bit probabilities are as close to 0.5 as possible. The quantization ranges are $\pm 4.5\sigma$ for the intensity, $\pm 3.0\sigma$ for the real part, $\pm 3.0\sigma$ for the imaginary part, and $\pm 4.5\sigma$ for the frequency. The quantization range of the phase is set from 0 to $2\pi$ because the wrapped phase is bounded within this interval. These ranges are selected to avoid excessive accumulation of samples at the quantization limits, which would reduce the min-entropy. In Fig. 5, the intensity and frequency exhibit approximately Gaussian distributions with slight asymmetry. In contrast, the phase exhibits a nearly uniform distribution, and the real and imaginary parts exhibit approximately trapezoidal distributions with symmetric peaks near both ends.

The probability distributions of the real and imaginary parts and the phase are more symmetric than those of the intensity and frequency. Symmetric distributions can help reduce bit bias under appropriate quantization. In addition, a uniform probability distribution is preferable to a Gaussian-like distribution in terms of the marginal min-entropy of the quantized samples, because it minimizes the maximum occurrence probability among the quantization levels. Therefore, the nearly uniform distribution of the phase and the symmetric distributions of the real and imaginary parts are expected to be beneficial for random number generation. However, temporal dependence between successive samples must be taken into account when evaluating the entropy of the quantized sequences.

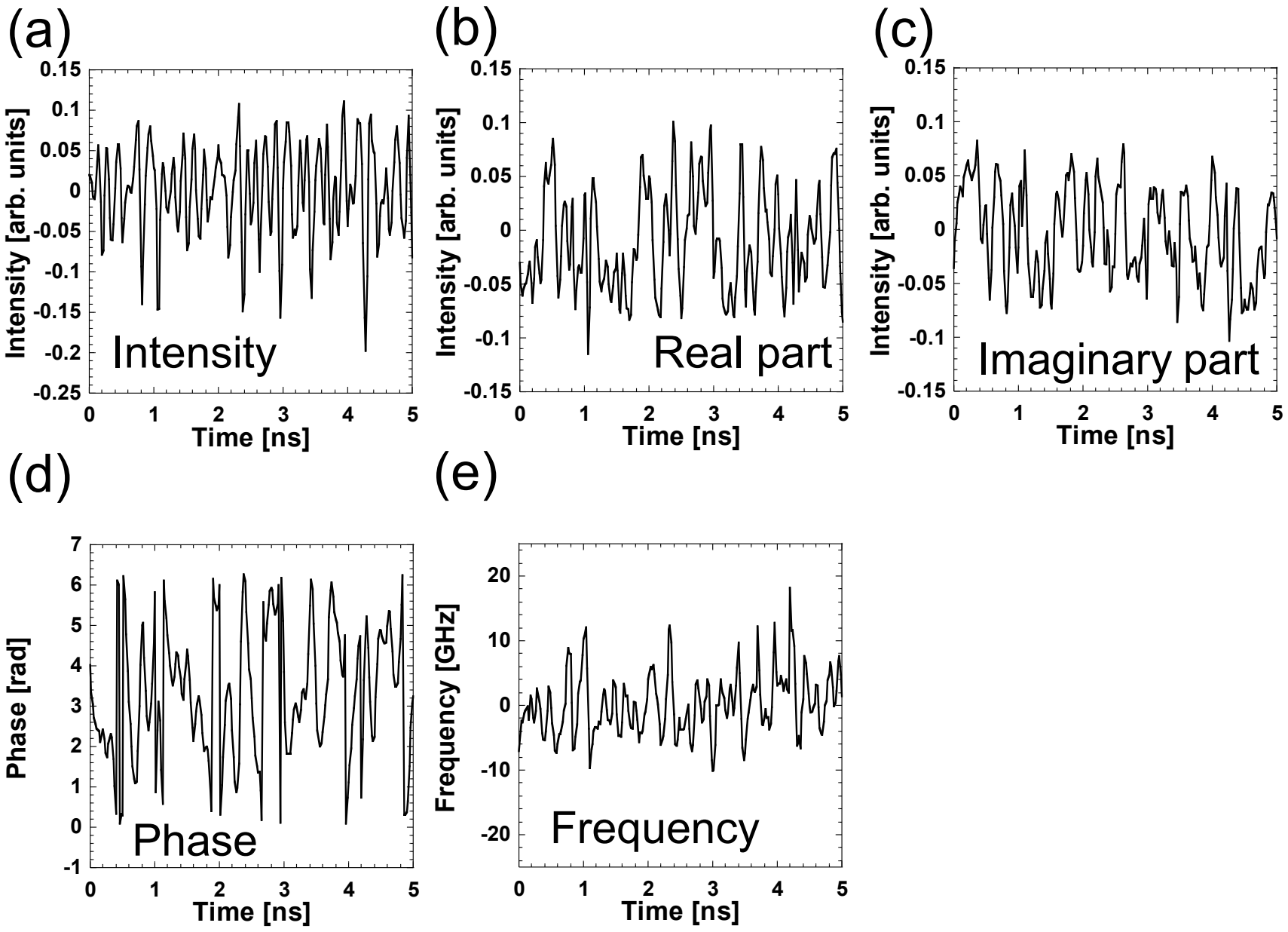

Fig. 3. Experimentally obtained temporal waveforms of (a) optical intensity, (b) real part and (c) imaginary part of the complex electric-field amplitude, (d) phase, and (e) frequency detuning dynamics relative to the LO. The phase is wrapped to the interval from 0 to $2\pi$. The frequency is reconstructed from the unwrapped phase using a 20 ps finite-difference interval. The LO is tuned to reduce the mean phase slope to approximately zero. The directly detected intensity signal in (a) is inverted by the photodetector.

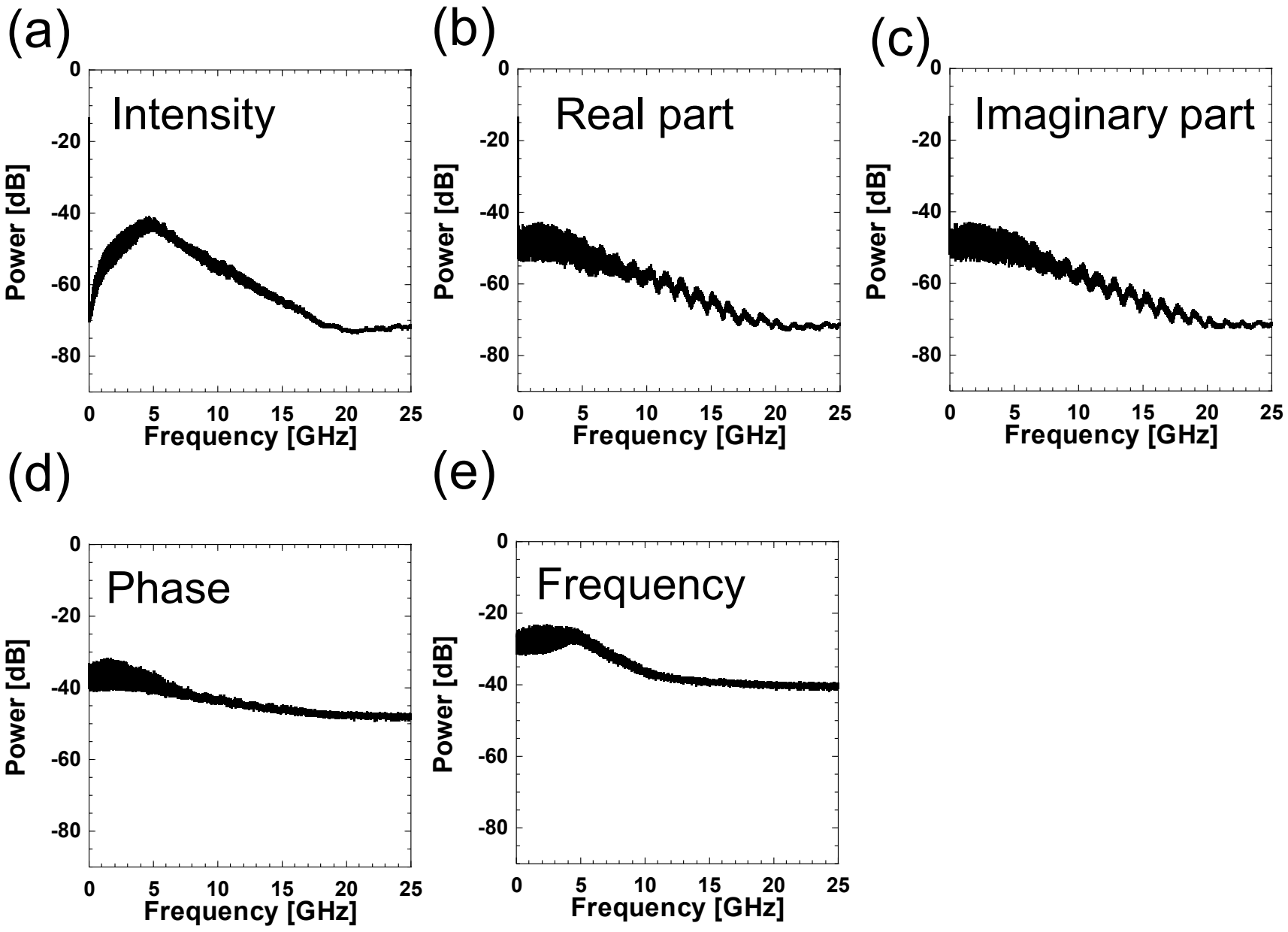

Fig. 4. Frequency spectra of (a) optical intensity, (b) real part and (c) imaginary part of the complex electric-field amplitude, (d) phase, and (e) frequency detuning dynamics. The spectra in (a)–(c) are measured using an RF spectrum analyzer, whereas those in (d) and (e) are calculated by applying an FFT to the reconstructed temporal waveforms.

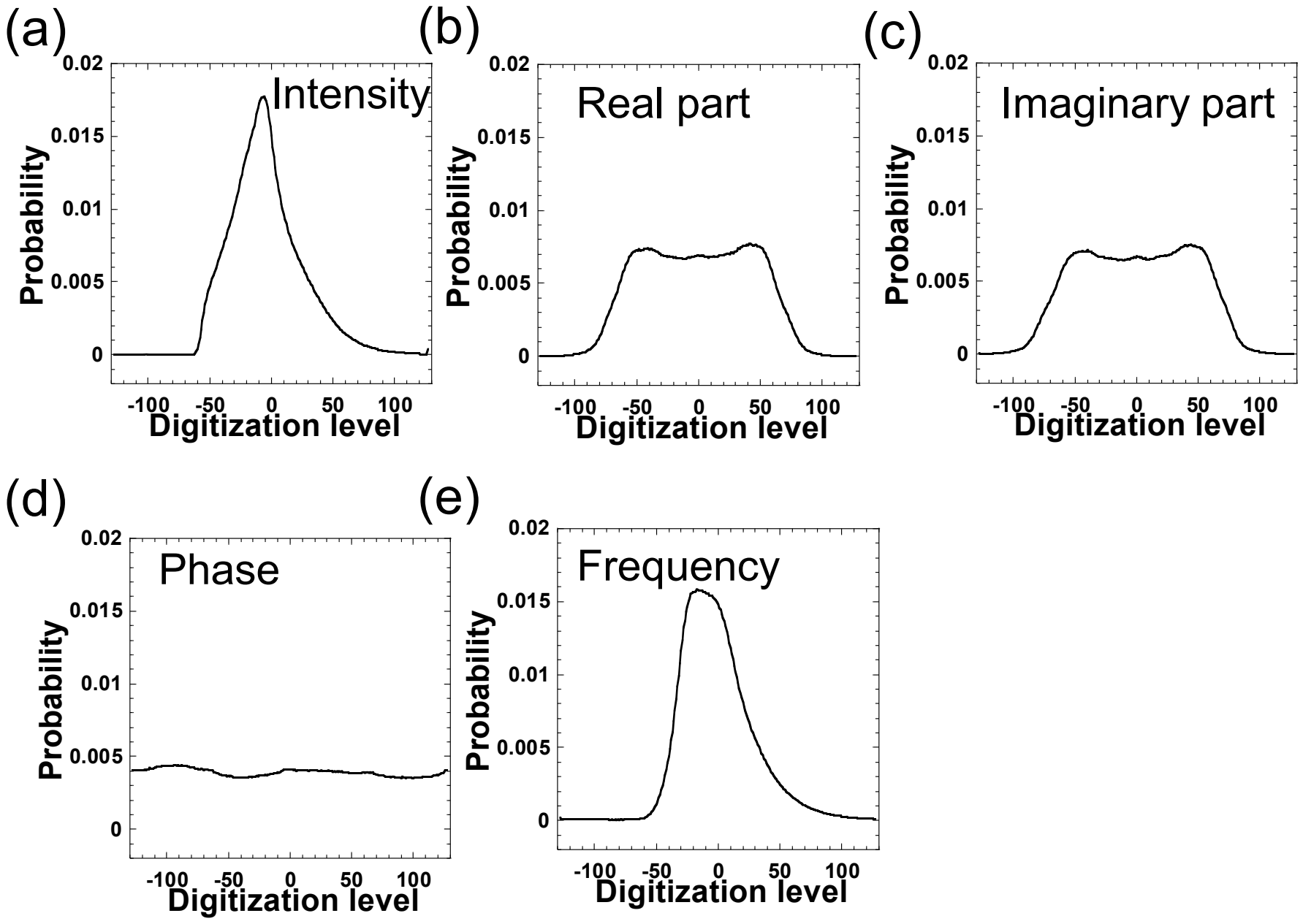

Fig. 5. Probability distributions of the 8-bit quantized (a) optical intensity, (b) real part, (c) imaginary part, (d) phase, and (e) frequency detuning dynamics. The quantization ranges are $\pm 4.5\sigma$ for the intensity and frequency, $\pm 3.0\sigma$ for the real and imaginary parts, and 0 to $2\pi$ for the phase, where $\sigma$ is the standard deviation of each temporal waveform. The signed quantization levels range from −128 to 127.

## 3. Estimation of min-entropy per sample

### *3.1 Estimation of min-entropy per sample for chaotic temporal waveforms*

We compare the quantized sequences of the five observables using seven entropy estimators described in the U.S. National Institute of Standards and Technology (NIST) Special Publication (SP) 800-90B [41]: Most Common Value, t-Tuple, LRS, MultiMCW, Lag, MultiMMC, and LZ78Y. The Most Common Value estimator evaluates the statistical bias of the symbol distribution. The t-Tuple and LRS estimators assess repeated symbol patterns, while MultiMCW, Lag, MultiMMC, and LZ78Y use prediction methods. The latter six estimators account for dependencies in the symbol sequences. For each estimator, we perform five evaluations using $10^6$ samples per evaluation and calculate the mean of the five estimates. To obtain a conservative estimate of the entropy across the seven estimators, we adopt the minimum of the seven mean values as the estimated min-entropy per sample, expressed in bits/sample. A higher estimate indicates lower predictability of the quantized sequences.

First, we investigate the min-entropy per sample of the 8-bit data acquired with the digital oscilloscope at a sampling rate of 50 GS/s. Figure 6(a) shows the estimated min-entropy per sample for the five observables using the NIST SP 800-90B estimators. The horizontal axis shows the number of retained most significant bits (MSBs), and the vertical axis shows the min-entropy per sample. For example, for the 8-bit sample ‘01101001’, retaining three MSBs yields ‘011’ (MSBs 1–3). Retaining more MSBs increases the number of possible symbols and preserves finer quantization resolution. Figure 6(a) shows the min-entropy per sample for the intensity, the real part, the imaginary part, the phase, and the frequency dynamics at 50 GS/s.

The estimated min-entropy of the real and imaginary parts and the phase exceeds 5 bits/sample when all eight bits are retained. In contrast, that of the intensity and frequency only exceeds 4 bits/sample. These results indicate that the real and imaginary parts and the phase have higher estimated min-entropy per sample than the intensity and frequency.

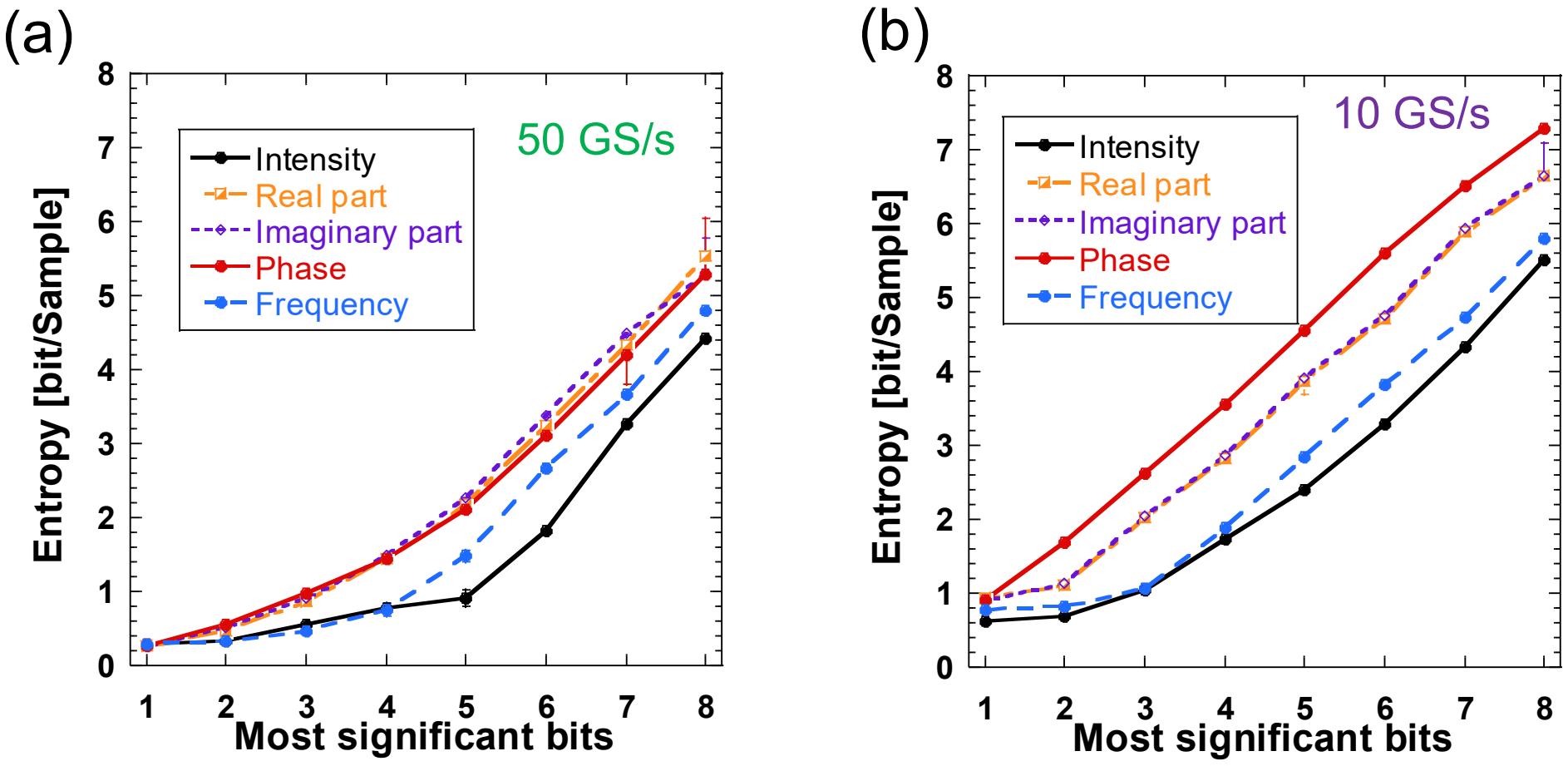

Fig. 6. Min-entropy per sample (bits/sample) estimated using estimators described in NIST SP 800-90B [41] for the quantized symbol sequences, plotted against the number of retained most significant bits (MSBs) at the sampling rates of (a) 50 GS/s and (b) 10 GS/s. Black: optical intensity; orange: real part of the complex electric-field amplitude; purple: imaginary part; red: phase; blue: frequency detuning. Each estimate uses $10^6$ samples; the minimum over the seven estimators is reported.

Next, we evaluate the min-entropy per sample at 10 GS/s, as shown in Fig. 6(b). The 10 GS/s data are obtained by retaining one in every five samples from the data acquired at 50 GS/s. At 10 GS/s, the estimated min-entropy of the phase exceeds 7 bits/sample when all eight bits are retained. The estimated min-entropy of the real and imaginary parts of the complex electric-field amplitude exceeds 6 bits/sample, and that of the intensity and frequency exceeds 5 bits/sample. The higher min-entropy at 10 GS/s is consistent with reduced temporal dependence between successive samples of the same laser dynamics, because reducing the sampling rate from 50 to 10 GS/s increases the sampling interval from 20 to 100 ps.

The difference in estimated min-entropy between the phase and the real and imaginary parts becomes more pronounced at 10 GS/s than at 50 GS/s. This difference may be attributed to the nearly uniform probability distribution of the phase shown in Fig. 5(d). At 50 GS/s, the min-entropy may be primarily limited by temporal correlations between successive samples. As the sampling rate decreases, these correlations may become weaker, allowing the benefit of the nearly uniform phase distribution to become more apparent in the min-entropy estimates at 10 GS/s.

## 4. Random number generation

### *4.1 Generation method*

In this section, we generate random bit sequences from the intensity, the real and imaginary parts of the complex electric-field amplitude, the phase, and the frequency dynamics of the chaotic semiconductor laser with optical feedback. We evaluate the generated sequences using NIST SP 800-22, a widely used statistical test suite for random bit sequences [42]. For each extracted bit position, we perform eleven NIST SP 800-22 evaluations, each using 1,000 sequences of $10^6$ bits, for a total of 11 Gbits. A test category is considered to pass according to the criteria for 1-Gbit data described in Refs. [1,42].

We use the individual bit extraction method for random bit generation [15,22]. In this method, chaotic temporal waveforms are sampled and quantized into 8-bit values, and a selected bit position is extracted from each sample. The higher-order bits primarily reflect larger-amplitude fluctuations of the chaotic waveform, whereas the lower-order bits are sensitive to finer fluctuations, including noise. Consequently, when the sampling interval is short relative to the characteristic time scale of the waveform, temporal correlations tend to be stronger in the higher-order bits than in the lower-order bits. The lower-order bits may therefore exhibit better statistical test performance. However, measurement noise from instruments such as photodetectors and oscilloscopes can also affect the observed chaotic waveforms, particularly the lower-order bits. Passing the statistical tests at higher bit positions thus suggests that useful fluctuations extend beyond the least significant bits, although the contribution of measurement noise should also be considered. The number of individual bit positions satisfying the statistical test criterion provides an indication of the number of bits that can be extracted per sample.

### *4.2 Results of random number generation*

Figure 7(a) shows the NIST SP 800-22 test results for random bit sequences obtained by individual bit extraction at 50 GS/s. The horizontal axis denotes the bit position within the 8-bit quantized data, and the vertical axis denotes the number of test categories passed out of 15. For each bit position $k$ counted from the least significant bit, eleven 1-Gbit datasets are evaluated. The median number of test categories passed is plotted, with error bars indicating the full range across the eleven evaluations. A median of 15 indicates that all 15 test categories pass in at least six of the eleven evaluations. We use this criterion to identify eligible individual bit positions throughout the following analysis. As shown in Fig. 7(a), only the random bit sequences generated from LSB 1 of the intensity dynamics satisfy this criterion. In contrast, the random bit sequences generated from LSBs 1–3 of the phase and frequency dynamics satisfy the criterion. Furthermore, the random bit sequences generated from LSBs 1–4 of the real and imaginary parts of the complex electric-field amplitude satisfy the criterion. These results indicate that the real and imaginary parts of the complex electric-field amplitude are the most suitable observables for random bit generation using a larger number of LSBs at 50 GS/s without post-processing.

Figure 7(b) shows the NIST SP 800-22 test results for individual bit extraction at 10 GS/s. At this sampling rate, the random bit sequences generated from LSBs 1–3 of the intensity dynamics satisfy the criterion. In contrast, the results for the other observables do not change substantially. The random bit sequences generated from LSBs 1–3 of the phase dynamics and LSBs 1–2 of the frequency dynamics satisfy the criterion. In addition, the random bit sequences generated from LSBs 1–3 of the real part and LSBs 1–4 of the imaginary part of the complex electric-field amplitude satisfy the criterion.

Table 1 summarizes the individual bit positions for which the random bit sequences pass all 15 NIST test categories. Unparenthesized entries indicate bit positions for which all 15 categories pass in at least six of the eleven evaluations and are used to identify eligible bit positions. Parenthesized entries indicate bit positions for which all 15 categories pass in one to five evaluations and are included for reference. When the sampling rate is reduced from 50 to 10 GS/s, the highest eligible bit position for the intensity increases from LSB 1 to LSB 3. However, no comparable improvement is observed for the other observables. It is worth noting that reducing the sampling rate from 50 to 10 GS/s does not substantially improve the NIST test results for the phase, the frequency, or the real and imaginary parts, despite the increase in estimated min-entropy per sample shown in Fig. 6.

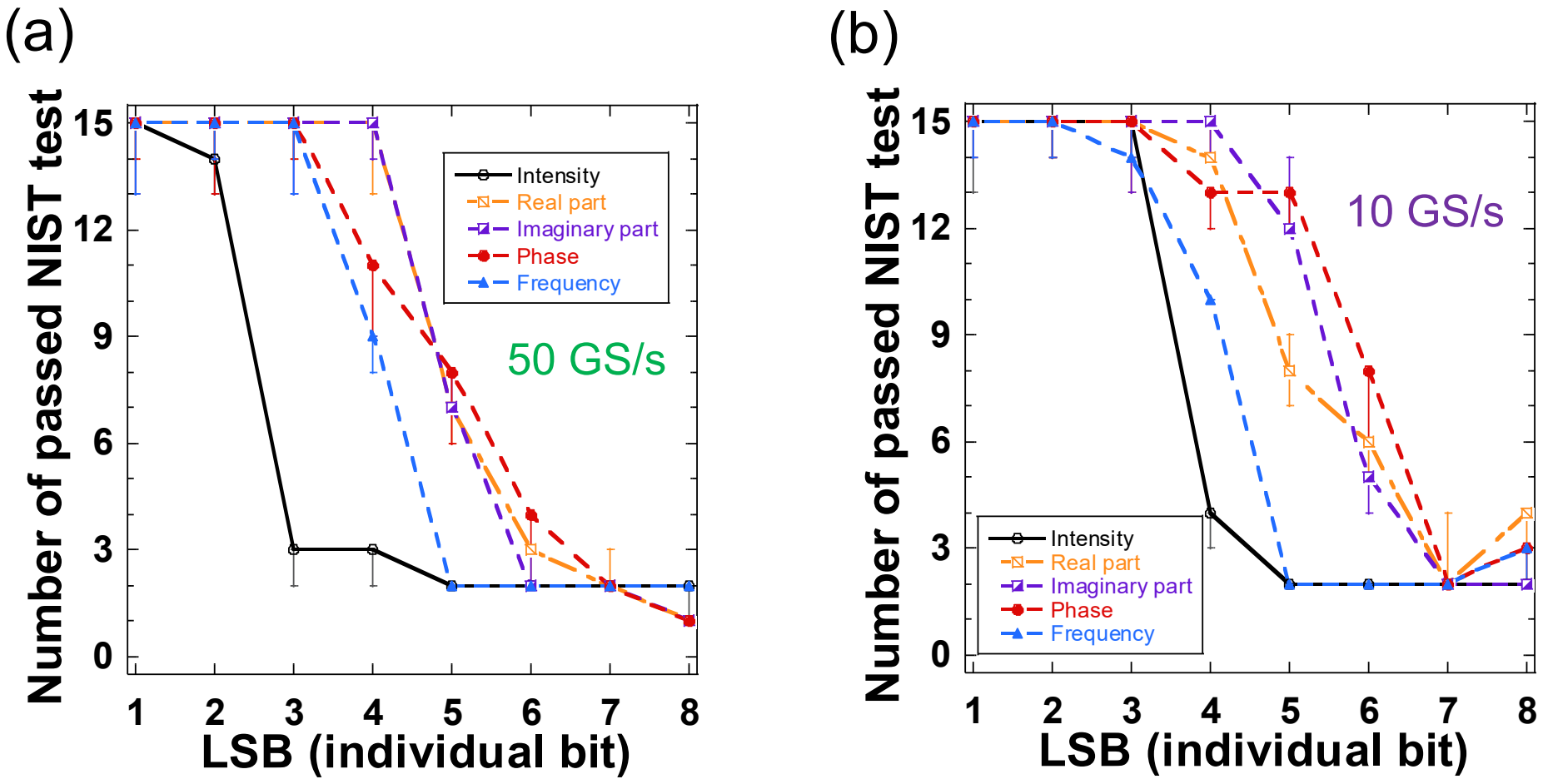

Fig. 7. NIST SP 800-22 results for random bits obtained by individual bit extraction at the sampling rates of (a) 50 GS/s and (b) 10 GS/s. The horizontal axis denotes the bit position counted from the least significant bit (LSB 1), and the vertical axis gives the number of test categories passed out of 15. Black: optical intensity; orange: real part; purple: imaginary part; red: phase; blue: frequency detuning. Symbols represent the mean number of tests passed out of the 15 NIST tests over 11 evaluations, and error bars indicate the range from the minimum to the maximum.

Table 1. Individual bit positions at which the extracted sequences pass all 15 NIST SP 800-22 test categories at the sampling rates of 50 and 10 GS/s without XOR post-processing. Bit positions are counted from LSB 1. Unparenthesized entries indicate bit positions for which all 15 test categories pass in at least six of the eleven evaluations. Parenthesized entries indicate bit positions for which all 15 test categories pass in one to five evaluations. Blue and red entries highlight differences between the results at 50 and 10 GS/s.

| Sampling rate | 50 GS/s | 10 GS/s |
| --- | --- | --- |
| Intensity | 1, (2) | 1, 2, 3 |
| Real part | 1, 2, 3, 4 | 1, 2, 3, (4) |
| Imaginary part | 1, 2, 3, 4 | 1, 2, 3, 4 |
| Phase | 1, 2, 3 | 1, 2, 3 |
| Frequency | 1, 2, 3 | 1, 2, (3) |

### *4.3 Random number generation using simple post-processing*

We introduce a simple post-processing method to improve the statistical properties of the generated bit sequences. In this section, random bits are generated using delayed XOR, a common approach to physical random number generation [5]. In this scheme, the original and time-delayed samples of a chaotic waveform, separated by a delay time $\tau$, are quantized into 8-bit values. A bitwise XOR operation is performed on these values to produce new 8-bit values, from which individual bit positions are extracted. Provided that the delay is appropriately chosen, delayed XOR can reduce bit bias and correlations and improve the statistical test performance of the extracted sequences [1,5].

For delayed XOR post-processing, the delay time is chosen to reduce temporal correlation between the original and time-delayed waveforms. We determine the delay using the autocorrelation function, which quantifies the correlation between a waveform and its time-delayed counterpart as a function of the delay. In this study, delay times of 5.0 ns and 25.0 ns are selected for the 50 and 10 GS/s data, respectively, corresponding to a delay of 250 samples at both sampling rates.

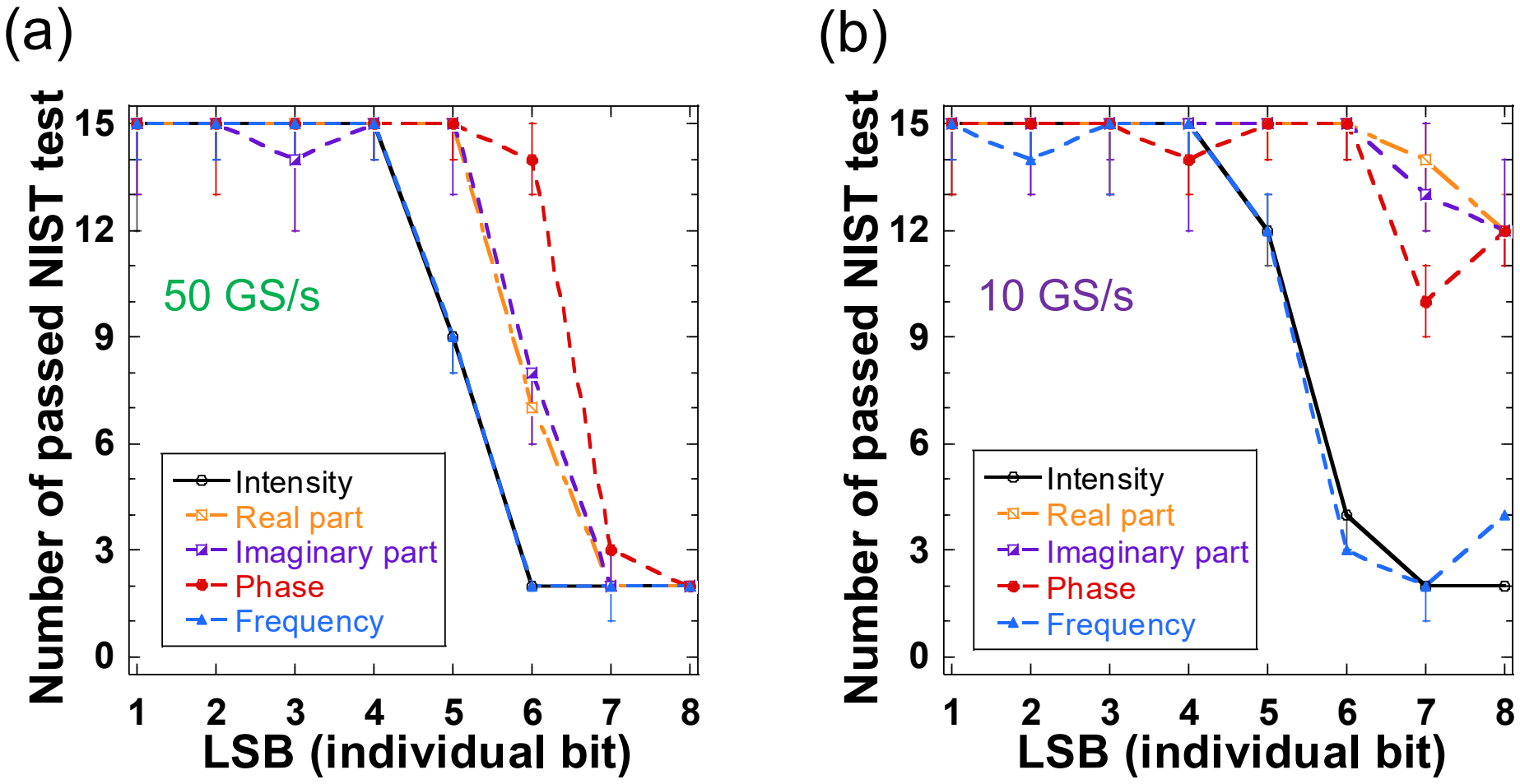

Fig. 8. NIST SP 800-22 results after delayed XOR post-processing at the sampling rates of (a) 50 GS/s with a delay of 5.0 ns and (b) 10 GS/s with a delay of 25.0 ns. Each bit of the quantized signal is XORed with the corresponding delayed bit before individual bit extraction. Black: optical intensity; orange: real part; purple: imaginary part; red: phase; blue: frequency detuning. Symbols represent the mean number of tests passed out of the 15 NIST tests over 11 evaluations, and error bars indicate the range from the minimum to the maximum.

Table 2. Individual bit positions at which the extracted sequences pass all 15 NIST SP 800-22 test categories after delayed XOR post-processing at the sampling rates of 50 and 10 GS/s, using delays of 5.0 and 25.0 ns, respectively. Unparenthesized entries indicate bit positions for which all 15 test categories pass in at least six of the eleven evaluations. Parenthesized entries indicate bit positions for which all 15 test categories pass in one to five evaluations. Bit positions are counted from LSB 1. Blue and red entries highlight differences between the results at 50 and 10 GS/s.

| Sampling rate | 50 GS/s | 10 GS/s |
| --- | --- | --- |
| Intensity | 1, 2, 3, 4 | 1, 2, 3, 4 |
| Real part | 1, 2, 3, 4, 5 | 1, 2, 3, 4, 5, 6, (7) |
| Imaginary part | 1, 2, (3), 4, 5 | 1, 2, 3, 4, 5, 6, (7) |
| Phase | 1, 2, 3, 4, 5, (6) | 1, 2, 3, (4), 5, 6 |
| Frequency | 1, 2, 3, 4 | 1, (2), 3, 4 |

Figure 8 shows the NIST SP 800-22 test results after delayed XOR post-processing. As shown in Fig. 8(a), the random bit sequences generated from LSBs 1–4 of the intensity and frequency satisfy the criterion at 50 GS/s. For the real part and the phase, LSBs 1–5 satisfy the criterion, whereas LSBs 1, 2, 4, and 5 satisfy the criterion for the imaginary part. Figure 8(b) shows the results at 10 GS/s. For the intensity and frequency, LSB 4 remains the highest eligible bit position. In contrast, for the real and imaginary parts and the phase, the highest eligible bit position increases to LSB 6. These results indicate that the real and imaginary parts of the complex electric-field amplitude and the phase support extraction from higher bit positions than the intensity and frequency under the tested conditions.

Table 2 summarizes the individual bit positions for which the generated random bit sequences pass all 15 NIST test categories, corresponding to the results shown in Fig. 8. For the real and imaginary parts of the complex electric-field amplitude and the phase, the highest eligible bit positions are LSB 5 and LSB 6 at sampling rates of 50 and 10 GS/s, respectively. In contrast, for the intensity and frequency, the highest eligible bit position is LSB 4 at both sampling rates. With delayed XOR post-processing, reducing the sampling rate from 50 to 10 GS/s increases the highest eligible bit position from LSB 5 to LSB 6 for the real and imaginary parts and the phase. This improvement may be attributable to reduced temporal correlations between successive samples. These results demonstrate the usefulness of the complex electric-field dynamics as physical entropy sources. As shown in Fig. 5, the nearly uniform distribution of the phase and the relatively symmetric distributions of the real and imaginary parts are favorable for random bit generation. For a single observable, the highest aggregate bit rate inferred from the individual bit-position tests is 250 Gb/s, obtained by extracting five eligible LSBs from either the real part or the phase at 50 GS/s with delayed XOR post-processing (5 bits/sample × 50 GS/s).

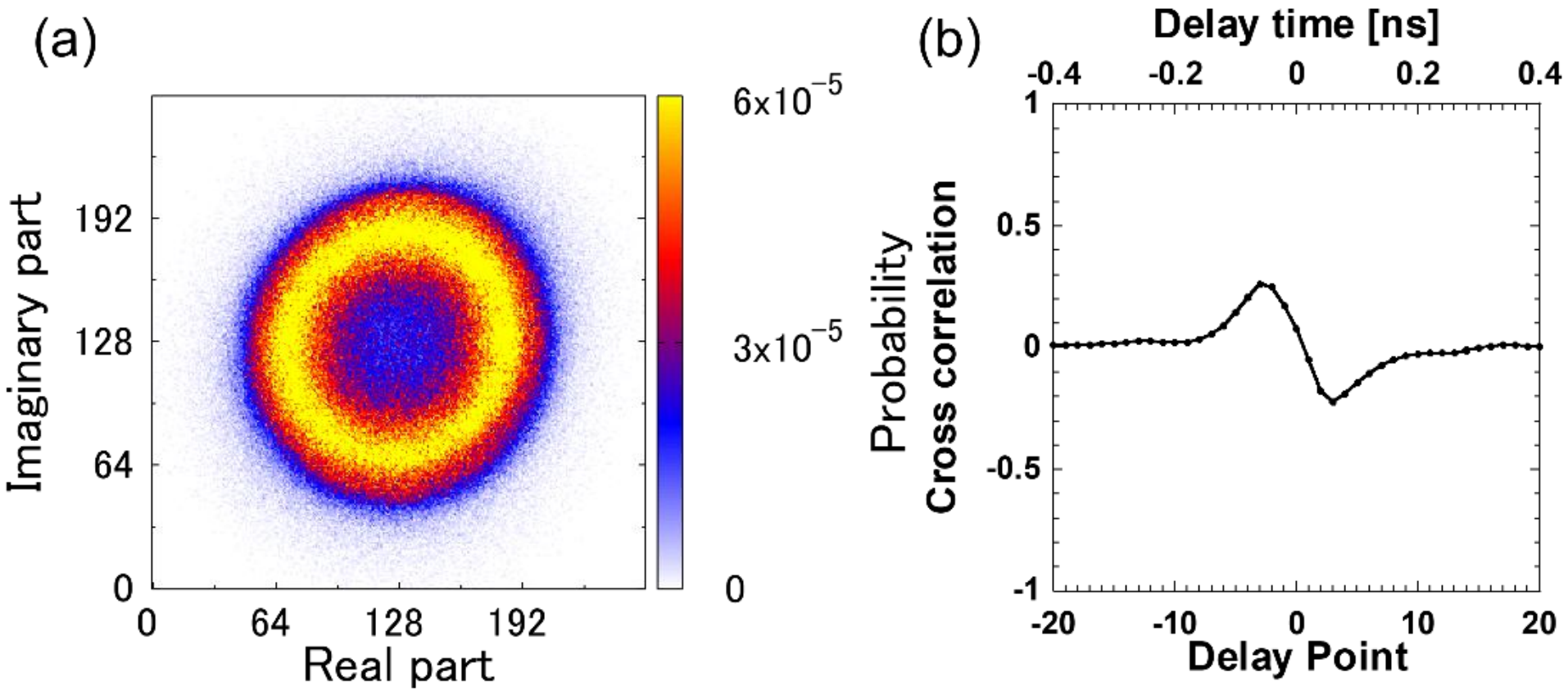

Fig. 9. Statistical relationship between the real and imaginary parts of the complex electric-field amplitude. (a) Joint probability distribution calculated from $10^7$ samples, with each component quantized to 8-bit levels from 0 to 255. The color scale indicates occurrence probability. (b) Cross-correlation as a function of the time delay applied to the imaginary part. The correlation coefficient at zero delay is 0.075.

## 5. Parallel random number generation

### *5.1 Characteristics of the real and imaginary parts of the complex electric-field amplitude*

In this section, we investigate parallel random bit generation using both the real and imaginary parts of the complex electric-field amplitude. First, we characterize the statistical relationship between the two components. Figure 9(a) shows a two-dimensional (2D) histogram of the real and imaginary parts of the complex electric-field amplitude. The horizontal and vertical axes represent the real and imaginary parts, respectively, quantized to 8-bit integer values ranging from 0 to 255. The color bar indicates the occurrence probability. The joint distribution exhibits an approximately annular shape in the complex electric-field plane. The occurrence probability gradually increases radially from the center at (128, 128), reaches a maximum along a circle with a radius of approximately 64, and then decreases sharply farther outward. This shape is consistent with the approximately trapezoidal marginal distributions of the real and imaginary parts with peaks near both ends, shown in Figs. 5(b) and 5(c). The zero-delay cross-correlation coefficient between the real and imaginary parts is 0.075, indicating weak linear correlation.

Figure 9(b) shows the cross-correlation function between the real and imaginary parts as a function of the time delay applied to the imaginary part. The correlation coefficient is close to zero at zero relative delay. However, small extrema in the cross-correlation function are observed at delay times of 0.06 and −0.06 ns. These features may be associated with the quadrature relationship between the real and imaginary parts. We use zero relative delay for random bit generation, where the measured linear correlation is weak.

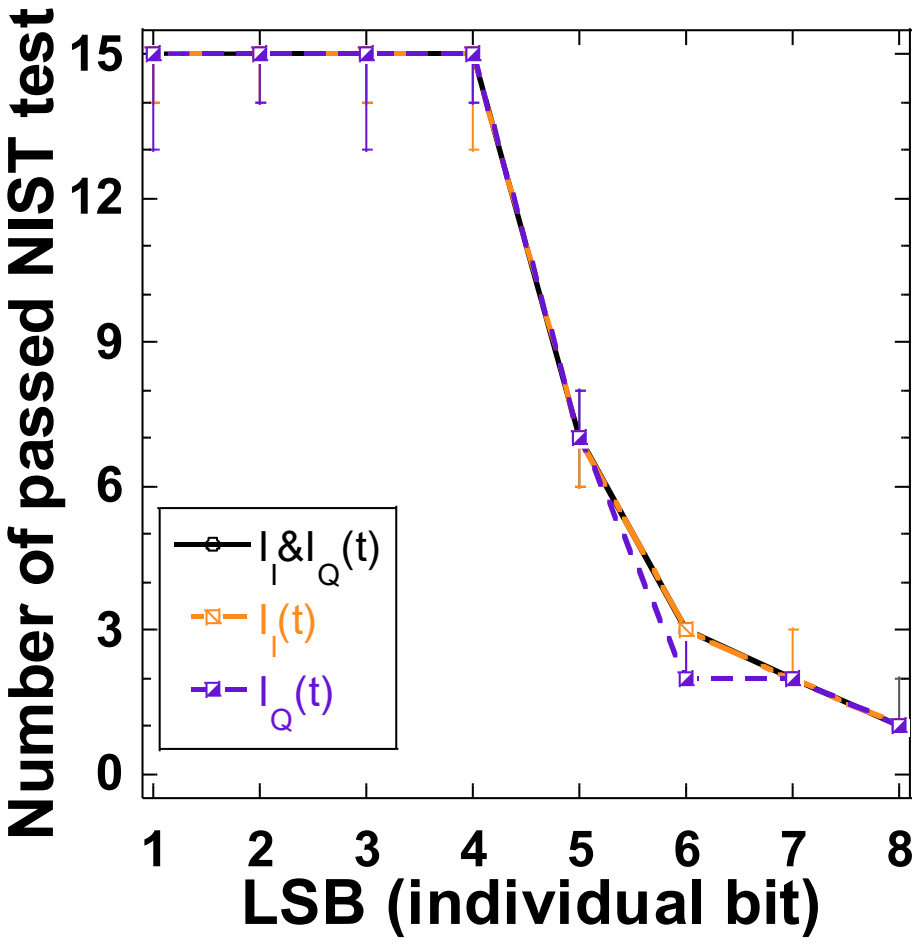

Fig. 10. NIST SP 800-22 results for individual bit extraction from the interleaved real and imaginary parts (black, $I_I\&I_Q(t)$), the real part only (orange, $I_I(t)$), and the imaginary part only (purple, $I_Q(t)$), sampled at 50 GS/s per component. The horizontal axis denotes the individual bit position used for random bit generation. Symbols represent the mean number of tests passed out of the 15 NIST tests over 11 evaluations, and error bars indicate the range from the minimum to the maximum. The criterion is satisfied for LSBs 1-4 in both the interleaved and individual sequences.

Table 3. Individual bit positions satisfying the NIST SP 800-22 criterion for the real part ($I_I(t)$), the imaginary part ($I_Q(t)$), and the interleaved sequence ($I_I\&I_Q(t)$) at the sampling rate of 50 GS/s per component. Bit positions are counted from the least significant bit (LSB 1) to the most significant bit (LSB 8) for 8-bit data. Using LSBs 1-4 of both components corresponds to an aggregate bit rate of 400 Gb/s.

| Sampling rate | 50 GS/s |
| --- | --- |
| $I_I(t)$ | 1, 2, 3, 4 |
| $I_Q(t)$ | 1, 2, 3, 4 |
| $I_I\&I_Q(t)$ | 1, 2, 3, 4 |

We demonstrate parallel random bit generation using the real and imaginary parts. The real and imaginary parts are sampled simultaneously at 50 GS/s per component, quantized to 8 bits, and interleaved in the order $I_I(t)$, $I_Q(t)$, $I_I(t+1)$, $I_Q(t+1)$, and so on. The interleaved sequence therefore has an effective sample rate of 100 GS/s. Individual bit positions are extracted from the quantized samples for random bit generation without post-processing. The use of two quadrature components from a single chaotic semiconductor laser offers the advantage of doubling the aggregate bit rate compared with extraction of the same number of bits per sample from a single component.

Figure 10 shows the results of the NIST SP 800-22 tests for random bit sequences generated by extracting individual LSBs from data sampled at 50 GS/s per component. The results obtained by interleaving the real and imaginary parts are shown in black. For comparison, the results obtained from the real and imaginary parts individually are shown in orange and purple, respectively. The random bit sequences generated from LSBs 1–4 satisfy the criterion, even when the real and imaginary parts are interleaved.

Table 3 summarizes the individual bit positions for which the generated random bit sequences satisfy the criterion. The interleaved sequences of the real and imaginary parts (denoted as $I_I \& I_Q(t)$) satisfy the criterion up to LSB 4, as do the sequences generated from the real and imaginary parts individually. These results indicate that interleaving the two components does not substantially degrade the observed statistical test performance of the individual bit sequences. The corresponding aggregate bit rate without post-processing is 400 Gb/s, based on extracting four LSBs from each of the two components at a sampling rate of 50 GS/s (4 bits/sample × 2 components × 50 GS/s).

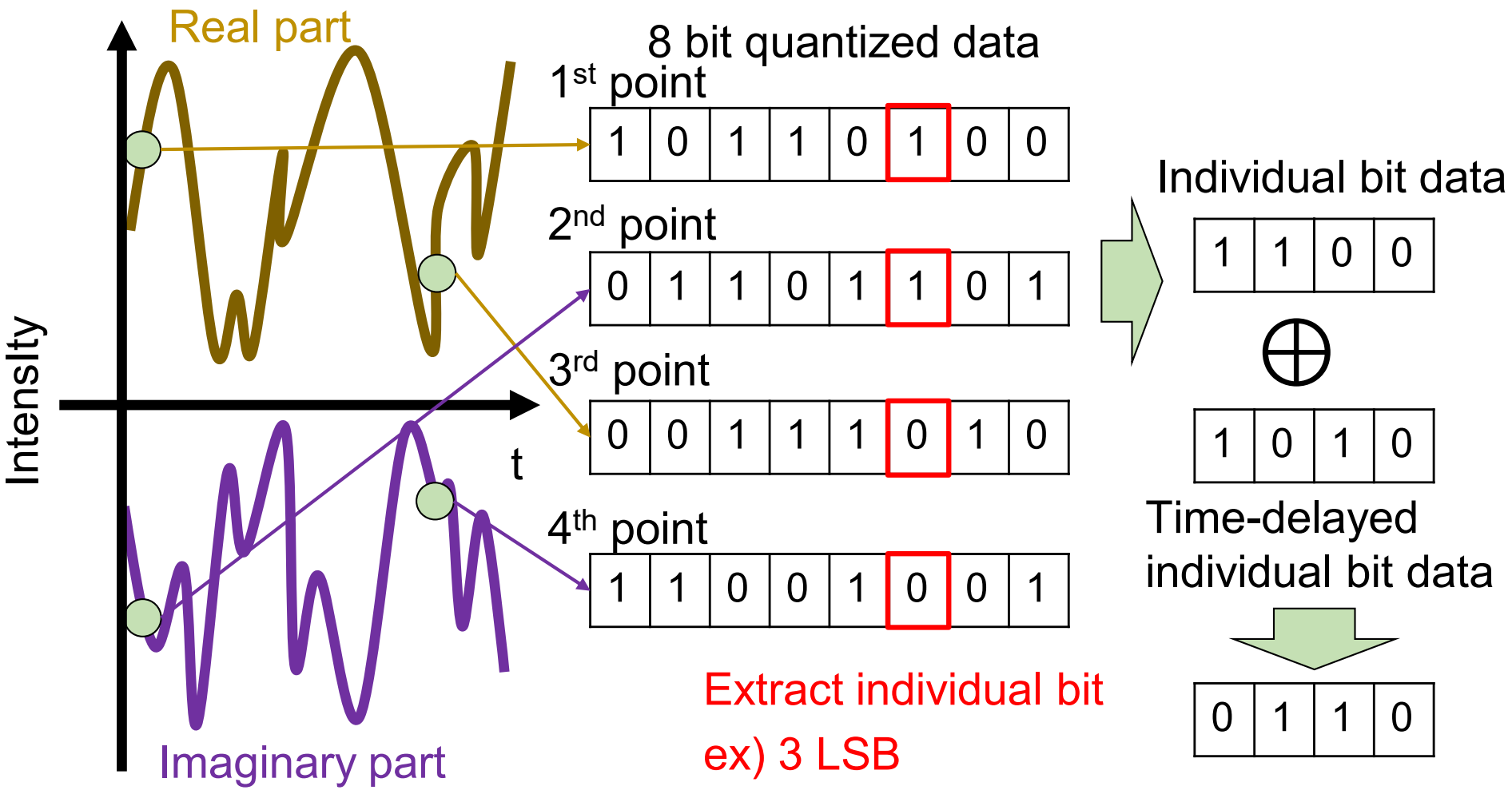

Fig. 11. Schematic of parallel random bit generation using the real and imaginary parts. The real and imaginary parts are sampled simultaneously, quantized to 8 bits, and interleaved. An individual bit position is extracted from each sample (LSB 3 is illustrated) and processed by delayed XOR.

## *5.2 Delayed XOR schemes using the real and imaginary parts*

To further increase the random bit generation rate, we introduce delayed XOR post-processing [5]. Figure 11 illustrates parallel random bit generation using the real and imaginary parts with delayed XOR. As described in Sec. 5.1, the real and imaginary parts are sampled simultaneously at 50 GS/s per component, quantized to 8 bits, and interleaved in the order $I_I(t)$, $I_Q(t)$, $I_I(t+1)$, $I_Q(t+1)$, and so on, yielding an effective sampling rate of 100 GS/s for the interleaved sequence. An individual bit position is extracted from each quantized sample. A corresponding bit sequence delayed by $\tau$ is also prepared. A bitwise XOR operation is performed between the original and delayed sequences to generate the post-processed random bit sequences.

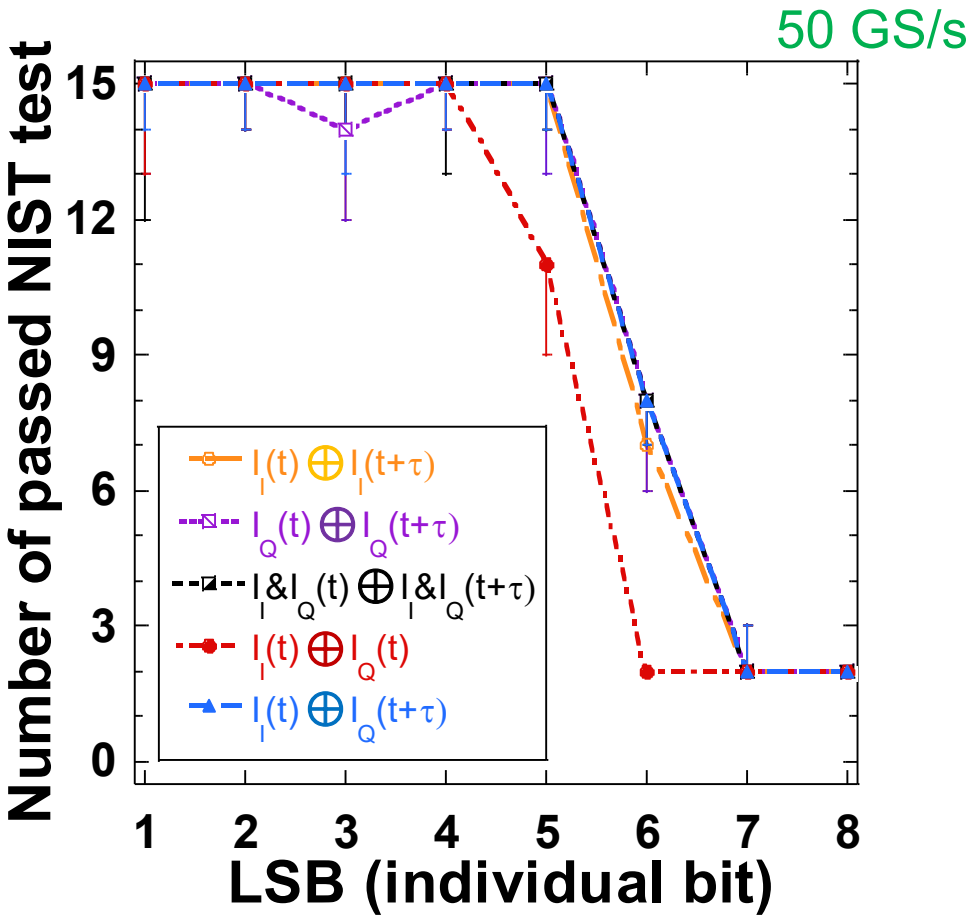

Fig. 12. NIST SP 800-22 results for delayed XOR schemes at the sampling rate of 50 GS/s per component. The schemes are as follows: orange: the real part and its time-delayed counterpart ($I_I(t) \oplus I_I(t+\tau)$); purple: the imaginary part and its time-delayed counterpart ($I_Q(t) \oplus I_Q(t+\tau)$); blue: the real part and the time-delayed imaginary part ($I_I(t) \oplus I_Q(t+\tau)$); black: the interleaved sequence of the real and imaginary parts and its time-delayed counterpart ($I_I\&I_Q(t) \oplus I_I\&I_Q(t+\tau)$); red: XOR between the real and imaginary parts without a time delay ($I_I(t) \oplus I_Q(t)$). The delay time is set to $\tau = 1.4$ ns, corresponding to 70 samples at 50 GS/s per component (a sampling interval of 20 ps), to reduce correlations between the original and time-delayed sequences.

Table 4. Individual bit positions at which the extracted sequences pass all 15 NIST SP 800-22 test categories for the XOR schemes (see the caption of Fig. 12 for details). Unparenthesized entries indicate bit positions for which all 15 test categories pass in at least six of the eleven evaluations. Parenthesized entries indicate bit positions for which all 15 test categories pass in one to five evaluations. Bit positions are counted from LSB 1 to LSB 8. Using LSBs 1-5 of both components in the interleaved delayed XOR scheme yields an aggregate bit rate of 500 Gb/s.

| Sampling rate | 50 GS/s |
| --- | --- |
| $I_I(t) \oplus I_I(t+\tau)$ | 1, 2, 3, 4, 5 |
| $I_Q(t) \oplus I_Q(t+\tau)$ | 1, 2, (3), 4, 5 |
| $I_I\&I_Q(t) \oplus I_I\&I_Q(t+\tau)$ | 1, 2, 3, 4, 5 |
| $I_I(t) \oplus I_Q(t)$ | 1, 2, 3, 4 |
| $I_I(t) \oplus I_Q(t+\tau)$ | 1, 2, 3, 4, 5 |

We investigate four combinations of the original and time-delayed bit sequences for delayed XOR post-processing: (i) the real part and its time-delayed counterpart (denoted as $I_I(t) \oplus I_I(t+\tau)$), (ii) the imaginary part and its time-delayed counterpart ($I_Q(t) \oplus I_Q(t+\tau)$), (iii) the real part and the time-delayed imaginary part ($I_I(t) \oplus I_Q(t+\tau)$), and (iv) the interleaved sequence of the real and imaginary parts and its time-delayed counterpart ($I_I\&I_Q(t) \oplus I_I\&I_Q(t+\tau)$), as illustrated in Fig. 11. For comparison, we also investigate the XOR operation between the real and imaginary parts without a time delay ($I_I(t) \oplus I_Q(t)$). The delay time is set to $\tau$ = 1.4 ns, corresponding to a delay of 70 samples at a sampling rate of 50 GS/s per component (a sampling interval of 20 ps), to reduce correlations between the original and time-delayed sequences.

Figure 12 and Table 4 summarize the results of the NIST SP 800-22 tests for random bit generation using the XOR schemes. For the real-part scheme ($I_I(t) \oplus I_I(t + \tau)$), LSBs 1-5 satisfy the criterion, whereas for the imaginary-part scheme ($I_Q(t) \oplus I_Q(t + \tau)$), LSBs 1, 2, 4, and 5 satisfy the criterion. For the cross-component delayed XOR scheme ($I_I(t) \oplus I_Q(t + \tau),$) and the interleaved delayed XOR scheme ($I_I \& I_Q(t) \oplus I_I \& I_Q(t + \tau)$), LSBs 1–5 satisfy the criterion. In contrast, only LSBs 1–4 satisfy the criterion for the XOR scheme without a time delay ($I_I(t) \oplus I_Q(t)$). Based on the individual bit-position evaluation, an aggregate bit rate of 500 Gb/s is achieved using delayed XOR on the interleaved sequence and extracting five LSBs from each of the two components at a sampling rate of 50 GS/s per component (5 bits/sample × 2 components × 50 GS/s). Furthermore, the combined 500-Gb/s bit sequence is evaluated using the NIST SP 800-22 test suite in its actual output order and passes all 15 test categories.

## 6. Discussion

The comparison of the five observables of the same chaotic semiconductor laser reveals that the choice of physical observable plays an important role in determining the performance of random number generation. The real and imaginary parts of the complex electric-field amplitude retain both amplitude and phase fluctuations, whereas direct detection of the optical intensity loses phase information. The nearly uniform distribution of the wrapped phase and the relatively symmetric distributions of the real and imaginary parts (Fig. 5) are favorable for random bit generation. The higher min-entropy per sample of these observables (Fig. 6) and the higher eligible bit positions after delayed XOR (Fig. 8) suggest that exploiting phase dynamics in addition to intensity dynamics is beneficial. In contrast, the reconstructed frequency does not necessarily exhibit the same statistical properties as the wrapped phase because it represents the temporal variation of the phase rather than the phase itself.

The comparison between sampling rates also reveals the importance of distinguishing between the min-entropy per sample and the random bit generation rate. Reducing the sampling rate from 50 to 10 GS/s increases the min-entropy per sample for all five observables. However, this improvement does not necessarily lead to an increase in the number of individual bit positions satisfying the statistical test criterion, as shown in Figs. 6 and 7. Moreover, reducing the sampling rate decreases the number of available samples per unit time. Therefore, the sampling rate, quantization range, and post-processing scheme should be jointly optimized to maximize the random bit generation rate rather than the min-entropy per sample alone.

Another important finding is that parallel random bit generation can be achieved by simultaneously utilizing the real and imaginary parts of the complex electric-field amplitude from a single chaotic laser. The weak zero-delay cross-correlation coefficient (0.075) and the statistical test results for the interleaved sequences indicate the usefulness of the two quadrature components for parallel bit extraction. The aggregate bit rate increases from 400 Gb/s without post-processing to 500 Gb/s with delayed XOR post-processing. However, weak linear correlation does not establish statistical independence, particularly given the joint probability distribution in Fig. 9(a). The joint entropy of the two components should therefore be evaluated by accounting for both temporal and intercomponent dependencies in future work.

For practical implementation, future work should address real-time acquisition and processing of both quadrature signals at high sampling rates, long-term stability of the entropy source, and continuous monitoring of its statistical properties. Integration of the chaotic laser source, coherent receiver, and high-speed processing circuitry would also be an important step toward compact, energy-efficient photonic random number generators. These developments could enable more effective utilization of the complex electric-field dynamics of chaotic lasers for high-speed physical random number generation.

## 7. Conclusions

We experimentally demonstrated coherent random number generation using a chaotic semiconductor laser with optical feedback. The real and imaginary parts of the complex electric-field amplitude were measured by optical coherent detection, the phase and the instantaneous frequency detuning were reconstructed from these measurements, and the intensity was measured by direct detection. Random bit sequences were generated from each observable and evaluated using statistical tests of randomness. Under the specified detection bandwidths and quantization settings, the real and imaginary parts of the complex electric-field amplitude and the phase exhibit higher min-entropy per sample and support extraction from higher bit positions that satisfy the statistical test criterion than the intensity and frequency. Furthermore, parallel random bit generation using the real and imaginary parts with delayed XOR achieved an aggregate bit rate of 500 Gb/s.

We demonstrated the usefulness of the complex electric-field dynamics for random bit generation by comparing multiple observables from the same semiconductor laser with optical feedback. The results highlight the importance of selecting suitable observables when designing random bit generators based on chaotic optical sources. Our findings provide experimental guidance for high-speed physical random number generation based on complex electric-field measurements, with potential applications in information security, large-scale numerical simulations, and generative artificial intelligence.

## 8. Appendix

### *8.1 Principle of optical coherent detection*

Optical coherent detection retrieves the complex electric-field dynamics by interfering the chaotic output of a semiconductor laser with a stable local oscillator (LO) [38]. The chaotic signal is generated by optical feedback and mixed with the LO in a 90° optical hybrid. The four interference outputs are detected in two balanced pairs to obtain the in-phase and quadrature components.

We write the signal and LO fields as

$$E_s(t) = A_s(t)e^{i\phi_s(t)}, \qquad E_l(t) = A_l e^{i\phi_l(t)}. \tag{A1}$$

where the subscripts $s$ and $l$ denote the signal and LO, respectively. The signal amplitude and phase vary in time, whereas the LO amplitude is assumed to be constant. The relative phase is $\Delta\phi(t) = \phi_s(t) - \phi_l(t)$, and the optical intensities are $I_s(t) = A_s^2(t)$ and $I_l = A_l^2$. This formulation includes both the carrier-frequency difference and the chaotic phase fluctuations.

For an ideal lossless hybrid with equally split inputs and matched polarizations, the four output intensities are

$$\begin{aligned} I_{1,2}(t) &= \tfrac{1}{4}[I_s(t) + I_l \pm 2A_s(t)A_l \cos\Delta\phi(t)], \\ I_{3,4}(t) &= \tfrac{1}{4}[I_s(t) + I_l \pm 2A_s(t)A_l \sin\Delta\phi(t)]. \end{aligned} \tag{A2}$$

where the upper and lower signs correspond to ports 1 and 2, and ports 3 and 4, respectively (see also Fig. 1). The output-port convention is chosen so that the quadrature channel has a positive sine term. Subtracting the two intensities in each balanced pair cancels the individual signal and LO intensity terms, giving

$$
\begin{aligned}
I_I(t) &= I_1(t) - I_2(t) = A_s(t)A_l \cos\Delta\phi(t), \\
I_Q(t) &= I_3(t) - I_4(t) = A_s(t)A_l \sin\Delta\phi(t).
\end{aligned}
\tag{A3}
$$

Here, detector responsivity and electrical gain are omitted; the measured electrical outputs are proportional to these differences. The two channels are the real and imaginary parts of the signal field in the LO reference frame, scaled by the LO amplitude. Their combination yields

$$
I_e(t) \equiv I_I(t) + iI_Q(t) = E_s(t)E_l^*(t) = A_s(t)A_l e^{i\Delta\phi(t)}. \tag{A4}
$$

where the asterisk denotes complex conjugation. Thus, division by the LO amplitude recovers the complex field in the LO reference frame, and the signal intensity can be reconstructed as $I_s(t) = |I_e(t)|^2/A_l^2$..

The phase and the instantaneous frequency difference relative to the LO are obtained from

$$
\begin{aligned}
\phi_e(t) = \mathrm{arg} I_e(t) = \mathrm{atan2}\left(I_Q(t), I_I(t)\right), \\
\Delta f_e(t) \simeq \frac{\phi_{e,u}(t) - \phi_{e,u}(t-\tau_f)}{2\pi\tau_f}.
\end{aligned}
\tag{A5}
$$

where atan2 is the four-quadrant inverse tangent (i.e., the two-argument arctangent function that determines the phase while accounting for the signs of both the real and imaginary parts), and the subscript $u$ denotes the temporally unwrapped phase. The wrapped phase can be mapped to the interval from 0 to $2\pi$ for random number generation, whereas the phase must be unwrapped before evaluating the frequency difference. The finite-difference interval is set to $\tau_f = 20$ ps, which is matched to the sampling interval of the temporal waveforms. Increasing this interval averages the frequency over a longer time and suppresses rapid fluctuations. The LO frequency is set close to the signal carrier frequency to reduce the mean phase slope, allowing the chaotic phase and frequency fluctuations to be extracted. The phase and frequency are obtained in floating-point format using Eq. (A5) and subsequently converted into 8-bit values by extracting the eight most significant bits (MSBs) for random bit generation.

**Funding.** Japan Society for the Promotion of Science (JP22H05195, JP25H01129); CREST Japan Science and Technology Agency (JPMJCR24R2).

**Disclosures.** The authors declare no conflicts of interest.

**Data availability.** Data underlying the results presented in this paper are not publicly available at this time but may be obtained from the authors upon reasonable request.

## References

1. A. Uchida, *Optical Communication with Chaotic Lasers, Applications of Nonlinear Dynamics and Synchronization* (Wiley-VCH, 2012).
2. A. Uchida, K. Amano, M. Inoue, K. Hirano, S. Naito, H. Someya, I. Oowada, T. Kurashige, M. Shiki, S. Yoshimori, K. Yoshimura, and P. Davis, “Fast physical random bit generation with chaotic semiconductor lasers,” Nat. Photonics **2**(12), 728–732 (2008).
3. K. Hirano, K. Amano, A. Uchida, S. Naito, M. Inoue, S. Yoshimori, K. Yoshimura, and P. Davis, "Characteristics of fast physical random bit generation using chaotic semiconductor lasers," IEEE Journal of Quantum Electronics **45**(11), 1367-1379 (2009).
4. I. Reidler, Y. Aviad, M. Rosenbluh, and I. Kanter, “Ultrahigh-speed random number generation based on a chaotic semiconductor laser,” Phys. Rev. Lett. **103**(2), 024102 (2009).
5. K. Hirano, T. Yamazaki, S. Morikatsu, H. Okumura, H. Aida, A. Uchida, S. Yoshimori, K. Yoshimura, T. Harayama, and P. Davis, “Fast random bit generation with bandwidth-enhanced chaos in semiconductor lasers,” Opt. Express **18**(6), 5512–5524 (2010).
6. I. Kanter, Y. Aviad, I. Reidler, E. Cohen, and M. Rosenbluh, “An optical ultrafast random bit generator,” Nat. Photonics **4**(1), 58–61 (2010).
7. Y. Akizawa, T. Yamazaki, A. Uchida, T. Harayama, S. Sunada, K. Arai, K. Yoshimura, and P. Davis, “Fast random number generation with bandwidth-enhanced chaotic semiconductor lasers at 8 _ 50 Gb/s,” IEEE Photonics Technol. Lett. **24**(12), 1042–1044 (2012).

8. J. Zhang, Y. Wang, M. Liu, L. Xue, P. Li, A. Wang, and M. Zhang, “A robust random number generator based on differential comparison of chaotic laser signals,” Opt. Express **20**(7), 7496–7506 (2012).
9. R. M. Nguimdo, G. Verschaffelt, J. Danckaert, X. Leijtens, J. Bolk, and G. Van der Sande, “Fast random bits generation based on a single chaotic semiconductor ring laser,” Opt. Express **20**(27), 28603–28613 (2012).
10. A.Wang, P. Li, J. Zhang, J. Zhang, L. Li, and Y.Wang, “4.5 Gbps high-speed real-time physical random bit generator,” Opt. Express **21**(17), 20452–20462 (2013).
11. N. Oliver, M. C. Soriano, D.W. Sukow, and I. Fischer, “Fast random bit generation using a chaotic laser: approaching the information theoretic limit,” IEEE J. Quantum Electron. **49**(11), 910–918 (2013).
12. X. Fang, B.Wetzel, J.-M. Merolla, J. M. Dudley, L. Larger, C. Guyeux, and J. M. Bahi, “Noise and chaos contributions in fast random bit sequence generated from broadband optoelectronic entropy sources,” IEEE Trans. Circuits Syst. I **61**(3), 888–901 (2014).
13. M. Virte, E. Mercier, H. Thienpont, K. Panajotov, and M. Sciamanna, “Physical random bit generation from chaotic solitary laser diode,” Opt. Express **22**(14), 17271–17280 (2014).
14. N. Li, B. Kim, V. N. Chizhevsky, A. Locquet, M. Bloch, D. S. Citrin, and W. Pan, “Two approaches for ultrafast random bit generation based on the chaotic dynamics of a semiconductor laser,” Opt. Express **22**(6), 6634–6646 (2014).
15. R. Sakuraba, K. Iwakawa, K. Kanno, and A. Uchida, “Tb/s physical random bit generation with bandwidth-enhanced chaos in three-cascaded semiconductor lasers,” Opt. Express **23**(2), 1470–1490 (2015).
16. X. Tang, Z.-M. Wu, J.-G. Wu, T. Deng, J.-J. Chen, L. Fan, Z.-Q. Zhong, and G.-Q. Xia, “Tbits/s physical random bit generation based on mutually coupled semiconductor laser chaotic entropy source,” Opt. Express **23**(26), 33130–33141 (2015).
17. T. Butler, C. Durkan, D. Goulding, S. Slepneva, B. Kelleher, S. P. Hegarty, and G. Huyet, “Optical ultrafast random number generation at 1 Tb/s using a turbulent semiconductor ring cavity laser,” Opt. Lett. **41**(2), 388–391 (2016).
18. P. Li, Y. Sun, X. Liu, X. Yi, J. Zhang, X. Guo, Y. Guo, and Y. Wang, “Fully photonics-based physical random bit generator,” Opt. Lett. **41**(14), 3347–3350 (2016).
19. P. Li, J. Zhang, L. Sang, X. Liu, Y. Guo, X. Guo, A. Wang, K. A. Shore, and Y. Wang, “Real-time online photonic random number generation,” Opt. Lett. **42**(14), 2699–2702 (2017).
20. P. Li, Y. Guo, Y. Guo, Y. Fan, X. Guo, X. Liu, K. Li, K. A. Shore, Y. Wang, and A. Wang, “Ultrafast fully photonic random bit generator,” J. Lightwave Technol. **36**(12), 2531–2540 (2018).
21. T. Yamazaki and A. Uchida, “Performance of random number generators using noise-based superluminescent diode and chaos-based semiconductor lasers,” IEEE J. Sel. Top. Quantum Electron. **19**(4), 0600309 (2013).
22. R. Takahashi, Y. Akizawa, A. Uchida, T. Harayama, K. Tsuzuki, S. Sunada, K. Arai, K. Yoshimura, and P. Davis, “Fast physical random bit generation with photonic integrated circuits with different external cavity lengths for chaos generation,” Opt. Express **22**(10), 11727–11740 (2014).
23. A. Karsaklian Dal Bosco, N. Sato, Y. Terashima, S. Ohara, A. Uchida, T. Harayama, and M. Inubushi, “Random number generation from intermittent optical chaos,” IEEE J. Sel. Top. Quantum Electron. **23**(6), 1801208 (2017).
24. K. Ugajin, Y. Terashima, K. Iwakawa, A. Uchida, T. Harayama, K. Yoshimura, and M. Inubushi, “Real-time fast physical random number generator with a photonic integrated circuit,” Opt. Express **25**(6), 6511–6523 (2017).
25. A. M. Hagerstrom, T. E. Murphy, and R. Roy, “Harvesting entropy and quantifying the transition from noise to chaos in a photon-counting feedback loop,” Proc. Natl. Acad. Sci. U. S. A. **112**(30), 9258–9263 (2015).
26. J. D. Hart, Y. Terashima, A. Uchida, G. B. Baumgartner, T. E. Murphy, and R. Roy, “Recommendations and illustrations for the evaluation of photonic random number generators,” APL Photonics **2**(9), 090901 (2017).
27. T. Okuma, K. Kanno, and A. Uchida, “Experimental estimation of sample entropy in a semiconductor laser with optical feedback for random number generation,” Frontiers in Complex Systems **2**, 1379464 (2024).
28. K. Kim, S. Bitter, Y. Zeng, S. Guazzotti, O. Hess, Q. J. Wang, and H. Cao, “Massively parallel ultrafast random bit generation with a chip-scale laser,” Science **371**(6532), 948–952 (2021).
29. M. J. Wishon, N. Li, D. Choi, D. S. Citrin, and A. Locquet, "Chaotic laser voltage: An electronic entropy source," Appl. Phys. Lett. **112**, 261101 (2018).
30. J.-R. Álvarez, S. Sarmiento, J. A. Lázaro, J. M. Gené, and J. P. Torres, “Random number generation by coherent detection of quantum phase noise,” Opt. Express **28**(4), 5538–5547 (2020).
31. X.-Z. Li and S.-C. Chan, “Heterodyne random bit generation using an optically injected semiconductor laser in chaos,” IEEE J. Quantum Electron. **49**(10), 829–838 (2013).
32. J. Ruan and S.-C. Chan, "Simultaneous coherent detection with baseband enhancement in chaotic random bit generation by an optically injected laser," IEEE J. Quantum Electron. **59**(5), 1400108 (2023).
33. A. Wang, B. Wang, L. Li, Y. Wang, and K. A. Shore, “Optical heterodyne generation of high-dimensional and broadband white chaos,” IEEE J. Sel. Top. Quantum Electron. **21**(6), 1800710 (2015).
34. A. Wang, L. Wang, P. Li, and Y. Wang, “Minimal-post-processing 320-Gbps true random bit generation using physical white chaos,” Opt. Express **25**(4), 3153–3164 (2017).
35. K. Yoshiya, Y. Terashima, K. Kanno, and A. Uchida, “Entropy evaluation of white chaos generated by optical heterodyne for certifying physical random number generators,” Optics Express **28**(3), 3686–3698 (2020).
36. D. Brunner, X. Porte, M. C. Soriano, and I. Fischer, “Real-time frequency dynamics and high-resolution spectra of a semiconductor laser with delayed feedback,” Sci. Rep. **2**, 732 (2012).

37. D. Brunner, M. C. Soriano, X. Porte, and I. Fischer, “Experimental phase-space tomography of semiconductor laser dynamics,” Phys. Rev. Lett. **115**, 053901 (2015).
38. K. Kikuchi, “Fundamentals of coherent optical fiber communications,” J. Lightwave Technol. **34**(1), 157–179 (2015).
39. S. Kudo, S. Numata, K. Kanno, and A. Uchida, “Experiment on extraction of complex electric-field amplitude in chaotic semiconductor laser for random number generation,” Proceedings of the 2022 Conference on Lasers and Electro-Optics Pacific Rim, Technical Digest Series (Optica Publishing Group, 2022), paper CThP13D_06.
40. S. Kudo, S. Numata, K. Kanno, A. Uchida, “Experiment on random number generation with chaotic dynamics of complex electric-field amplitude in semiconductor laser,” Proceedings of 2022 International Symposium on Nonlinear Theory and Its Applications (NOLTA 2022) **1**, pp. 327-330 (2022).
41. E. Barker and J. Kelsey, “Recommendation for the entropy sources used for random bit generation,” NIST Draft Special Publication 800-90B, second draft (2016).
42. A. Rukhin, J. Soto, J. Nechvatal, M. Smid, E. Barker, S. Leigh, M. Levenson, M. Vangel, D. Banks, A. Heckert, J. Dray, S. Vo, and L. E. Bassham III, National Institute of Standards and Technology (NIST), Special Publication 800-22, Revision 1a (2010).